\documentclass[journal]{IEEEtran}
\usepackage[T1]{fontenc}
\usepackage{amsmath,amssymb}
\usepackage{graphicx}
\usepackage{booktabs}
\usepackage{array}
\usepackage{adjustbox}
\usepackage{float}
\usepackage{cite}
\usepackage{xcolor}
\usepackage{microtype}
\usepackage[colorlinks=true,linkcolor=blue!50!black,citecolor=blue!50!black,urlcolor=blue!50!black]{hyperref}
\usepackage[capitalise,nameinlink]{cleveref}
\crefname{figure}{Fig.}{Figs.}
\Crefname{figure}{Fig.}{Figs.}
\crefname{section}{Section}{Sections}
\crefname{table}{Table}{Tables}

\newenvironment{compactlist}{\begin{list}{\textbullet}{\setlength{\leftmargin}{1em}\setlength{\labelwidth}{0.6em}%
  \setlength{\labelsep}{0.4em}\setlength{\itemsep}{1pt}\setlength{\parsep}{0pt}\setlength{\topsep}{2pt}%
  \setlength{\partopsep}{0pt}}}{\end{list}}

\newcommand{\MSE}{\mathrm{MSE}}
\newcommand{\um}{\,\textmu m}
\newcommand{\nm}{\,nm}

\begin{document}

\title{Arbitrary Spectral Synthesis with Neural-Network-Controlled Photonic Integrated Circuits: A Numerical Study}

\author{Clement~Deleau, Nour~Bouajina, Jason~Chemin, and Yuichiro~K.~Kato%
\thanks{This work has been submitted to the IEEE for possible publication. Copyright may be transferred without notice, after which this version may no longer be accessible. This work was supported by JSPS (KAKENHI \mbox{JP24KF0092}, \mbox{JP24K17627}, \mbox{JP25K21704} and \mbox{JP23H00262}), JST (ASPIRE \mbox{JPMJAP2310}, CREST \mbox{JPMJCR25A1}), MEXT (ARIM \mbox{JPMXP1225UT1088}) and RIKEN Incentive Research Projects.}%
\thanks{C. Deleau is with the Quantum Optoelectronics Research Team, RIKEN Center for Advanced
Photonics, Wako, Saitama 351-0198, Japan, and with the Nanoscale Quantum Photonics Laboratory, RIKEN Pioneering Research
Institute, Wako, Saitama 351-0198, Japan (e-mail: clement.deleau@riken.jp). Corresponding author: Cl\'ement Deleau.}%
\thanks{N. Bouajina is with the Quantum Optoelectronics Research Team, RIKEN Center for Advanced Photonics, Wako,
Saitama 351-0198, Japan.}%
\thanks{J. Chemin is with Epitech, 94270 Le Kremlin-Bic\^etre, France.}%
\thanks{Y. K. Kato is with the Quantum Optoelectronics Research Team, RIKEN Center for Advanced Photonics, Wako, Saitama
351-0198, Japan, and with the Nanoscale Quantum Photonics Laboratory, RIKEN Pioneering Research Institute, Wako, Saitama
351-0198, Japan.}}

\markboth{Preprint}%
{Deleau \MakeLowercase{\textit{et al.}}: Arbitrary Spectral Synthesis with Neural-Network-Controlled PICs}

\maketitle

\begin{abstract}
We numerically investigate arbitrary spectral processing with programmable photonic integrated circuits, focusing on the highly degenerate inverse problem of finding modulator settings that reproduce a desired response. We simulate six circuit architectures over 1540--1560~nm, using 1,024 target spectra in the style of human-designed filters. At comparable modulator counts, a hybrid cascade of Mach--Zehnder interferometers (MZIs) with tunable all-pass ring resonators in both arms comes closest to the targets when each circuit is fitted by least squares from many random initial settings (random starts). We study how its accuracy depends on the circuit size and component parameters, and benchmark descent and metaheuristic optimization algorithms, revealing a non-convex landscape with numerous competing solutions that challenge conventional descent optimization. To reduce computation, we use an artificial neural network, trained through the exact differentiable circuit model without labelled solutions, to either replace least-squares fitting or start it close to a good solution. For a cascade of eight ring-loaded MZIs, the network alone is about as accurate as one random-start fit, at about 3,000 times lower cost after training. One fit started from its prediction matches the best of about 750 random-start fits, and a multi-head neural network, with each head's prediction refined by one fit, beats 4,096 random-start fits, for over 200 times less computation. Finally, on simulated chips with fabrication errors of known form, a one-time calibration of a chip model and brief fine-tuning of the network let every target be computed offline, as accurately as fitting on the chip itself.
\end{abstract}


\begin{figure}[!t]
  \centering
  \includegraphics[width=\columnwidth]{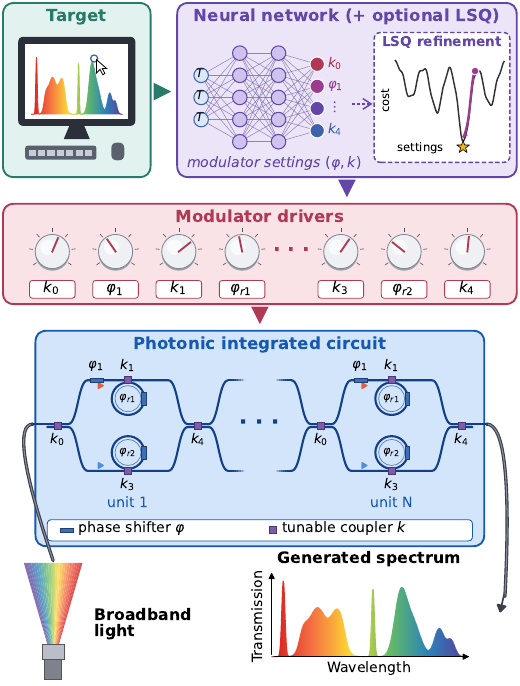}
  \caption{Concept. A target spectrum is sent to an artificial neural network that proposes a combination of modulator settings, optionally refined by least-squares fitting on the exact circuit model. The settings are applied to the modulators of a photonic integrated circuit, which shapes the transmission of broadband light into the target spectrum.}
  \label{fig:concept}
\end{figure}

\section{Introduction}
\label{sec:intro}

Conventional integrated optical filters have their spectral response defined at the design stage, whereas many applications require dynamic reconfigurability after fabrication. In wavelength-division-multiplexed optical networks, programmable filters enable dynamic wavelength routing, passband adjustment, and spectral gain equalization \cite{Strasser2010}. Beyond telecommunications, tailored spectral responses are valuable for microwave-photonic signal processing \cite{Marpaung2019}, optical pulse and spectrum shaping \cite{Weiner2000}, and reconfigurable sensing and adaptive spectrometric applications \cite{Yao2023}.

Advances in programmable photonic integrated circuits now enable increasingly complex optical transfer functions within reconfigurable devices \cite{Bogaerts2020,Perez2017}. Meshes of Mach--Zehnder interferometers (MZIs) provide programmable linear transformations between optical ports \cite{Reck1994,Clements2016}, while arm asymmetry gives a sinusoidal wavelength response and ring resonators use recirculation to steepen spectral edges \cite{Madsen1999}. Demonstrations include band-pass and band-stop filters, Chebyshev and elliptic responses using MZIs loaded with coupled rings \cite{Wang2022}, and reconfigurable filtering in general-purpose photonic meshes \cite{Perez2017,PerezLopez2020}.

However, realizing a particular filter response and programming a circuit to reproduce an arbitrary target spectrum are different challenges. Once the circuit is fabricated, its geometry is fixed, unlike in device-level inverse design \cite{Molesky2018,Ma2021}, and spectral synthesis becomes an inverse problem: finding the modulator settings that best reproduce a desired transfer function, for tens of modulators. The resulting optimization landscape is high-dimensional, non-convex, and often highly degenerate, with distinct modulator settings producing nearly identical spectra. Finding accurate solutions can therefore require many least-squares (LSQ) fits from random starting points, which is particularly costly on experimental hardware where each circuit evaluation requires a measurement.

Artificial neural networks (NNs) offer an alternative to repeated numerical optimization and are widely used for inverse problems in photonics \cite{Ma2021,Liu2018,Cavicchioli2025}. The inverse mapping, however, is not unique. When distant settings give similar spectra, direct regression averages incompatible solutions and misses the target. Tandem networks \cite{Liu2018}, mixture density networks (MDNs) \cite{Bishop1994}, canonical solution selection and label-free training through a differentiable simulator \cite{Jiang2019,Jiang2020} can address this ambiguity. NN predictions can then replace the optimization or serve as its starting point \cite{Amos2023,Baker2019}. Fair comparisons need equal compute against strong random-start baselines \cite{Ren2020}. How many random starts a learned start can replace for a fixed, strongly degenerate spectral-synthesis circuit, and how this changes with circuit size, have not been measured.

In this work, we numerically investigate programmable spectral synthesis, focusing on a hybrid MZI--ring cascade (\cref{fig:concept}) consisting of feed-forward MZI units with an independently tunable all-pass ring resonator in each arm. We examine both the spectral synthesis capabilities of programmable circuits and the computational challenge of configuring them to reproduce arbitrary target spectra. We first briefly describe the circuit simulation and the fitting and scoring pipeline used to compare all methods (\cref{sec:setup}), and then organize the study in three steps:

\begin{itemize}
\item \textbf{Circuit architecture} (\cref{sec:part1}): We analyze six circuit families at comparable modulator counts to evaluate their spectral-synthesis capabilities. We then study how the accuracy of the best circuit, the hybrid MZI--ring cascade, depends on its size (studied up to 13 cascaded units) and component parameters.

\item \textbf{Numerical optimization} (\cref{sec:part2}): We characterize the non-unique optimization landscape and benchmark ten descent and metaheuristic optimization algorithms, alone or followed by LSQ, comparing their spectral accuracy and computational cost in terms of circuit evaluations and core-seconds.

\item \textbf{Neural-network-assisted optimization} (\cref{sec:part3}): We train NNs that predict the modulator settings for a target and evaluate them both on their own and as starting points for LSQ, comparing accuracy and computational cost with random-start fitting. Three training approaches are compared and optimized, and we then let the networks propose several candidate settings per target to improve performance. Finally, on simulated chips with fabrication errors, we calibrate a model of each chip once from measured spectra, fine-tune the network on it, and test the modulator settings computed offline.
\end{itemize}

Together, these investigations explore the trade-offs between spectral synthesis accuracy, circuit complexity, and optimization cost, while assessing the potential of physics-trained NNs for efficient programming of high-dimensional photonic filters. The target sets, the circuit models and the code are released as an open benchmark; further details are in the Supporting Information (SI).
\section{Common setup}
\label{sec:setup}

\subsection{Platform and physics}
We model 2\um{}$\times$220\nm{} silicon strip waveguides (fundamental TE mode) with a conservative loss of 1~dB/cm (0.1~dB/cm was measured
for this geometry \cite{Zhang2021}). Their effective and group indices, $n_\mathrm{eff}=2.82$ and
$n_g=3.72$ at 1550\nm{} (mode-solver estimate, with first-order dispersion; SI Sec.~S1), are used in a 1540--1560\nm{}
window. Every waveguide section of length $L$, MZI arms and rings included, multiplies the field by $e^{-\alpha L/2}$, with
$\alpha$ the power loss coefficient. Directional couplers are described by their field coupling $k$,
\begin{equation}
  C(k) = \begin{pmatrix} t & ik \\ ik & t \end{pmatrix}, \qquad t=\sqrt{1-k^2},
\end{equation}
and each ring is an all-pass filter with transmission
\begin{equation}
  r(\lambda) = \frac{t_r - a\,e^{i\theta(\lambda)}}{1 - t_r\,a\,e^{i\theta(\lambda)}}, \qquad
  \theta(\lambda) = \frac{2\pi}{\lambda} n_\mathrm{eff}(\lambda) L_r + \varphi_r,
\end{equation}
where $L_r$ is the ring length, $\varphi_r$ the heater phase and $a=e^{-\alpha L_r/2}$ its round-trip amplitude.

\paragraph*{Modulator settings and their ranges} Every phase is set by a thermo-optic heater, which needs roughly 30--110\um{} per $\pi$
\cite{Strain2015,Harris2014,TOreview2024}. We conservatively take MZI arms of at least 200\um{} and rings of at
least 100\um{}, enough for a $\pi$ heater and, in each ring, a tunable coupler. Couplings are tuned between 0 and 1, and
MZI phases are periodic. Ring phases span $[0,\pi]$ here.

\begin{figure}[!t]
  \centering
  \includegraphics[width=\columnwidth]{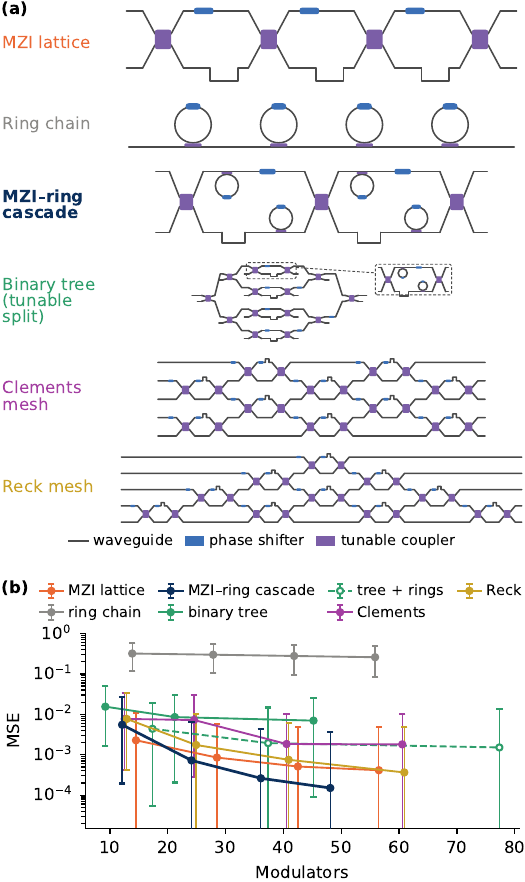}
  \caption{Circuit families. (a)~Concept schematics of the six families.
  (b)~Median MSE against the number of modulators, best of 2,048 random-start LSQ fits per target. Brackets:
  10th--90th percentiles over the targets.}
  \label{fig:families}
\end{figure}

\subsection{Targets, pipeline and metric}
\label{sec:pipeline}
The targets are two sets of 1,024 and 256 spectra in the style of human-designed filters: pass and stop bands, notches, steps, Gaussian peaks, sinusoids, free-form shapes through control points and their mixtures, drawn by hand or generated in the same style (SI Sec.~S1). Because no lossy circuit reaches 100\% transmission, every target is
multiplied by 0.95, so that no architecture or loss setting is penalized for an unreachable plateau. Costlier studies use smaller subsets of these targets, stated with each result.

\textit{Fitting.} The core optimizer is LSQ (SciPy's \texttt{least\_squares}, trust-region reflective,
exact Jacobian, 200-call cap \cite{Virtanen2020,Branch1999}). It fits the target on 200 wavelength points, the fit grid,
and its error there is the fit-grid mean squared error (MSE). The fit landscape has many local minima (\cref{sec:landscape}), so LSQ from
different starting points ends in different solutions. To measure what a circuit can reach, and not what a single run
happens to find, we run LSQ from many starting points drawn uniformly within the ranges of the modulator settings, the same for every method (random starts), and keep the best fit, which is then polished on a grid ten times
finer ($10\times$ polish) to remove hidden ripple, narrow resonances of weakly coupled rings that fall between
the 200 fit points (SI Fig.~S1). 

\textit{Figures of merit and cost.} Every method, with or without LSQ, is scored on the same $10\times$ grid, of $M\approx2{,}000$ points (SI Sec.~S1), by the MSE:
\begin{equation}
  \MSE = \frac{1}{M}\sum_{j=1}^{M}\bigl(|T(\lambda_j)|^2 - y(\lambda_j)\bigr)^2.
\end{equation}
Cost is counted in processor core-seconds per target, including every
circuit evaluation and Jacobian, and network training in core-hours.

\section{Circuit architecture}
\label{sec:part1}

\subsection{Circuit types at comparable modulator counts}
\label{sec:families}
We first compare six circuit types on the same physics, targets and pipeline, at comparable numbers of modulators
(\cref{fig:families}a):
\begin{itemize}
  \item an MZI lattice without rings ($N$ units, each a coupler, a delayed arm and a phase, closed by a
  final coupler; $2N+1$ modulators);
  \item a ring-only chain of $N$ all-pass rings on one bus waveguide ($2N$ modulators);
  \item a hybrid MZI--ring cascade, which combines the two: cascaded MZI units with a ring in each arm, $6N+1$ modulators;
  \item a balanced binary tree: a tunable $1\to N$ splitter, an asymmetric MZI in each of the $N$ branches and a programmable binary
  recombiner ($6N-3$ modulators, $N=2,4,8$), also tested with two tunable rings inside
  each branch MZI ($10N-3$ modulators);
  \item Reck \cite{Reck1994} and Clements \cite{Clements2016} meshes of MZIs with two tunable couplers with internal and external phases, each
  with its own arm delay, used from one input to one output port ($2N(N-1)$ modulators for $N$ ports, $N=3$--6).
\end{itemize}
All six are feed-forward. The response is a product of transfer matrices, which keeps simulation fast and makes an
exact Jacobian cheap to compute. The derivative with respect to any modulator setting follows from one forward and one backward
(adjoint) pass through the matrices (SI Sec.~S1). We quantify circuit size by the number of modulators (individually driven heaters), not by footprint. Each family was given several similar sets of
physical parameters (delays, ring lengths; three delay sets for the meshes, SI Table~S1), and the best set was chosen on the 256 separate targets.

\begin{figure*}[!t]
  \centering
  \includegraphics[width=\textwidth]{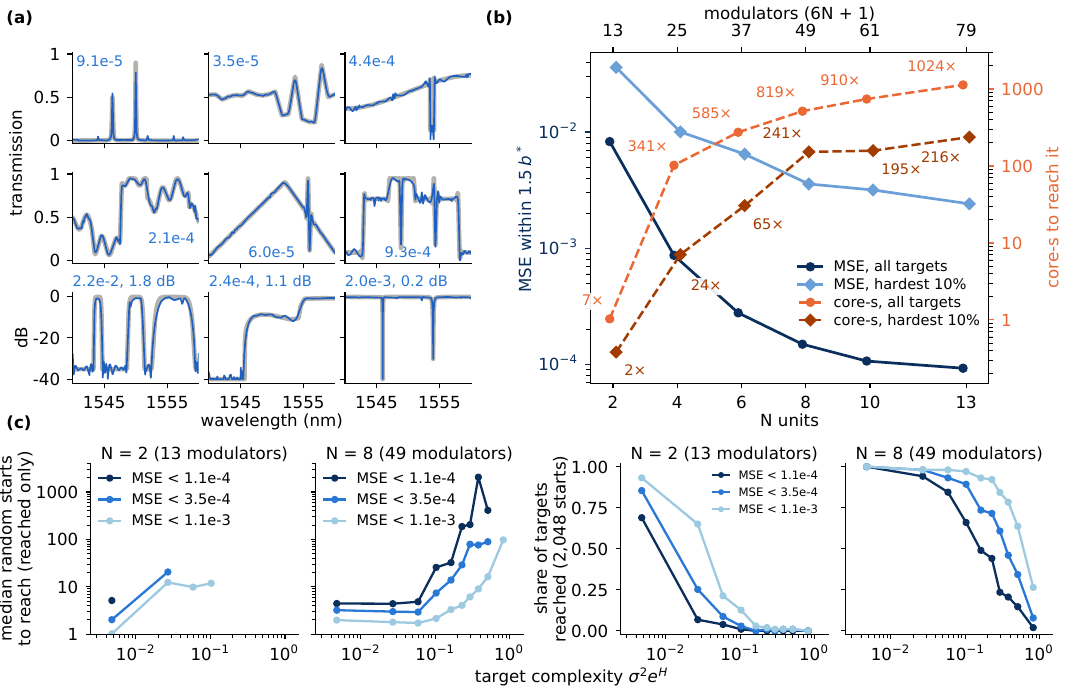}
  \caption{The final circuit: ring-loaded MZI cascade. (a)~Nine fits at $N=8$: target (dark) and best of 1,024 random-start fits (blue), with
  its MSE. Bottom row in dB, fitted with a dB term in the objective (SI Sec.~S2.C). (b)~Against the number of units $N$: median MSE within $1.5\,b^*$ of the best MSE $b^*$ reachable for each target (left; \cref{sec:examples}) and median total computation, labelled with the number of corresponding random starts (right). All targets and
  the hardest 10\% by $\sigma^2e^{H}$. (c)~Against target complexity $\sigma^2e^{H}$ (deciles;
  \cref{sec:examples}), for $N=2$ and 8: median random starts to reach each error threshold (left pair) and share of targets
  reaching it (right pair).}
  \label{fig:examples}
\end{figure*}

\Cref{fig:families}b shows the result for the best of 2,048 random-start fits on the same targets for every family. At the largest size the hybrid MZI--ring cascade reaches the lowest error, more than $2\times$ below the next best, the lattice and the Reck mesh, which both use more modulators. Each other circuit family fails in its own way. The ring-only chain cannot go low, since all-pass rings only add loss dips. The tree is too smooth, even with rings, and the meshes ripple; tunable couplers improve both meshes clearly over fixed 50:50 ones (SI Sec.~S2.A), but the Clements mesh barely improves with size, because only part of a rectangular mesh shapes the response between one input and one output port. The tree and the meshes also split the light over several waveguides but are read at one port, so the light sent to the other ports is lost, whereas in the two-port cascade and lattice the next coupler recombines the light leaving each arm. The lattice follows broad shapes, but its many long units cap its transmission near 0.87 through insertion loss (about 0.6~dB for 28 units, against 0.16~dB for 8 cascade units).

The rings give the hybrid cascade its reach. Their resonant response, nonlinear in the modulator settings, produces sharp
features that a lattice without rings approaches only with 3--4$\times$ more MZI units, each adding loss and footprint
(SI Sec.~S2.A). The same nonlinearity makes the fit degenerate. The result keeps improving with more starts, and few starts end
near the best. Because of its high reach per modulator, we use the hybrid cascade for the rest of the paper.

\subsection{Physical parameters of the final circuit}
\label{sec:physparams}
\paragraph*{The unit and its lengths} One unit of the hybrid cascade (\cref{fig:families}a) consists of an input coupler $k_0$, two arms and an output coupler
$k_4$. Arm 1 has length $L_\mathrm{MZI}+L_1$, a phase shifter $\varphi_1$ and ring~1 (coupling $k_1$, phase
$\varphi_{r1}$); arm 2 has length $L_\mathrm{MZI}+L_2$ and ring~2 (coupling $k_3$, phase $\varphi_{r2}$). This gives
seven modulators per unit. Consecutive units share one coupler (two consecutive couplers would act as one; SI Sec.~S2.B), so $N$ units have $6N+1$ modulators: 13, 25, 37 and 49 for $N=2$, 4, 6 and 8.
All the delay is in arm~2 ($L_\mathrm{MZI}=200$\um{}, $L_1=0$, $L_2$ between 0 and 76\um{}), and the rings are 100--120\um{}
long, all distinct. We chose these lengths among 66 sets of ring lengths and delay schedules, screened on the same 256 targets. The winner, short rings and a linear delay schedule, reaches about 30\% lower MSE than the median set, and half of the sets lie within about
10\% of that median. The reach depends only weakly on the exact lengths (SI Fig.~S2a; details and final values in SI Sec.~S2.B). Distinct ring lengths give each ring its own free spectral range (FSR), so the
resonances of different rings fall at different wavelengths across the window instead of competing for the same
features, which also eases the optimization.
\paragraph*{Ranges, window, loss and platform} Periodic MZI phases give a median error about a fifth (21\%) lower than phases bounded to $[0,\pi]$. A full $2\pi$
range on the rings would gain little, but would need heaters, and so rings, about twice as long. The spectral window matters most. At $N=8$ the median
error grows about twenty times from a 10 to a 40\nm{} window with the same
number of points (SI Fig.~S2b). Window and FSR are set by the modulator size (heater length $\to$ minimum ring length $\to$ FSR; SI Sec.~S1). Shorter rings, with shorter heaters, would widen the
FSR and improve the fits further; the minimum ring length is the current main limit on fitting quality here.
With targets scaled by 0.95, loss up to 1~dB/cm makes no difference (SI Fig.~S2c), and a silicon nitride version is slightly worse (SI Sec.~S2.B).

\subsection{Example fits and scaling with the number of units}
\label{sec:examples}
\Cref{fig:examples}a shows nine fits of the final circuit at $N=8$, from smooth shapes to sharp, many-featured ones. Fitting in dB also works: with a dB term in the objective, at $N=8$ the median root-mean-square dB error of the best fit is 0.28~dB (SI Sec.~S2.C).

To rank targets by difficulty we use $\sigma^2e^{H}$, where $\sigma^2$ is the variance of the detrended target, i.e.\ the strength of its ripples, and $e^{H}$, with $H$ the entropy of its normalized Fourier power spectrum, is its effective number of ripple periods. Strong ripples need nearly complete interference at many wavelengths at once, and each extra period needs a Fourier component that a circuit with fixed delays and ring FSRs may not supply. Over the targets, $\sigma^2e^{H}$ ranks the best error at Spearman $\rho=0.79$ ($N=8$).

To follow the gain to larger $N$, we define the best reachable MSE $b^*$ as the lowest error found by any of the 4,096--8,192 random starts run on a target, and measure the error at $1.5\,b^*$ (\cref{fig:examples}b). It falls from $8.3\times10^{-3}$ at $N=2$ to $1.5\times10^{-4}$ at $N=8$ and saturates beyond $N\approx10$ ($1.1$--$0.92\times10^{-4}$ for $N=10$--13).

\Cref{fig:examples}c compares $N=2$ and $N=8$ (deciles of $\sigma^2e^{H}$, 2,048 random starts per target): the larger circuit reaches more complex targets. At $N=2$ only the simplest targets are fitted well, while at $N=8$ most are. Only the most complex tenth (p90 about $3$--$4\times10^{-3}$ at $N=8$) stays beyond the circuit, for every method in this paper (SI Sec.~S2.D).

\section{Numerical optimization}
\label{sec:part2}

\begin{figure}[!tp]
  \centering
  \includegraphics[width=\columnwidth]{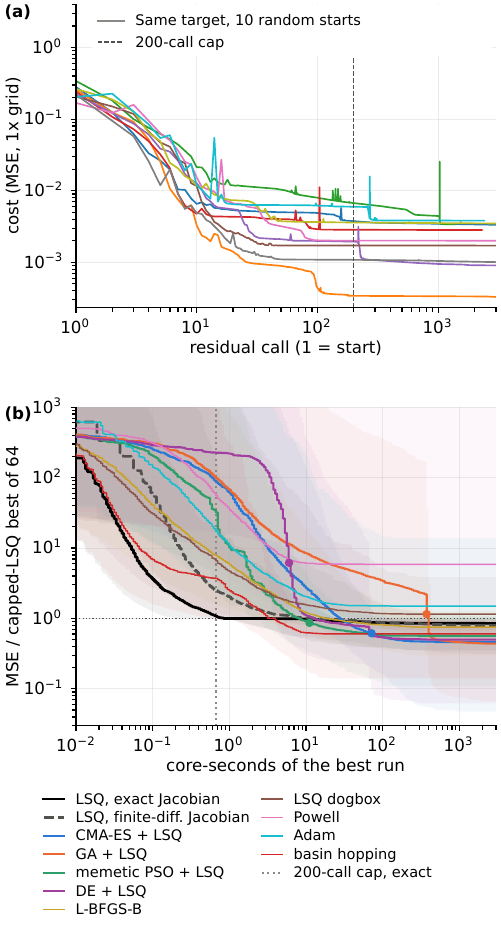}
  \caption{Convergence at $N=8$. (a)~Ten LSQ fits from random starts on one median-difficulty target: MSE against residual
  evaluations, run to 3,000. Vertical dash: the 200-evaluation cap used in this work. (b)~Median MSE over the 1,024
  test targets of each method's best of 64 runs from random starts, relative to the target's best capped LSQ fit, against
  the core-seconds of that run alone. Bands: 10th--90th percentiles over targets. Dots: median hand-over to LSQ.
  Vertical line: median time at which the LSQ cap stops. Stopping rules: SI Sec.~S3.}
  \label{fig:traces}
\end{figure}

\subsection{Degeneracy and the error landscape}
\label{sec:landscape}
The extra reach of larger circuits comes at a search cost (\cref{fig:examples}b, right axis): the random starts needed to come
within $1.5\,b^*$ rise from 7 at $N=2$ to about 800 at $N=8$.
For a fixed circuit, the next obstacle is now the landscape.
\Cref{fig:traces}a follows ten LSQ fits from random starts on one target of median difficulty. The error drops for
about 20 calls and then stalls, and different random starts on the same target end spread over a decade. Nearly all fits (95\%) stop at the 200-call
cap, and raising the cap to 3,000 lowers the error of a fit by a median of only 5\% (SI Sec.~S3): the fits crawl rather than converge.

The landscape holds many equally good and very different solutions. The number of distinct minima within 2$\times$ of the
best grows with the number of starts without saturating; at $N=8$, a median target has none at 64 starts, 5 at 1,024 and
22 at 4,096 (SI Fig.~S4a). These minima sit in isolated basins. Along straight lines between pairs of good minima the error rises to a
median 760$\times$ its value at the ends, and every pair shows a barrier (SI Sec.~S3). Pairs of solutions with very different modulator settings have nearly the same spectrum (SI Fig.~S4b).

\subsection{Optimizer benchmark}
\label{sec:optimizers}
A landscape of many isolated basins is where a descent method is weakest. Like a ball rolling downhill, LSQ refines whatever basin it starts in. Many metaheuristics instead spread a set of candidates over the ranges of the modulator settings, like a swarm, and move them toward the lowest points any of them has found, so the set can leave a basin. We
therefore asked whether other optimizers, in particular metaheuristic ones, find better solutions, and at what cost.
We compared ten optimizers under the scoring of \cref{sec:pipeline}. Five are descent methods: LSQ with the trust-region reflective and dogbox methods, the bounded limited-memory Broyden--Fletcher--Goldfarb--Shanno method (L-BFGS-B) \cite{Byrd1995} with the exact gradient, Powell's method \cite{Powell1964}, and Adam \cite{Kingma2015} on the modulator settings through the differentiable circuit model. Five are metaheuristics, run alone or followed by LSQ: a genetic algorithm (GA), memetic particle swarm optimization (PSO) \cite{Petalas2007}, differential evolution (DE) \cite{Storn1997}, the covariance matrix adaptation evolution strategy (CMA-ES) \cite{Hansen2001}, and basin hopping \cite{Wales1997}, which alternates random kicks with LSQ. All methods start from the same random modulator settings, and Jacobian calls are charged
at their measured cost; targets, budgets, snapshots and hyperparameters are in SI Sec.~S3 and Table~S3.

At a fixed short computation budget, LSQ wins: at the time one LSQ run needs for its 200 calls (0.66~core-s, vertical line in \cref{fig:traces}b), no other method reaches a lower error. Given more time to converge, the metaheuristic methods tend to go deeper (\cref{fig:traces}b): finished by LSQ, they end at about half the error of capped LSQ and win on
about three quarters of the targets. Run to convergence, however, 
the other descent methods do no better than LSQ.

The two kinds of method thus do different jobs. LSQ is a fine tuner that reaches the bottom of a basin within a few
tens of calls but cannot leave it. Metaheuristics explore and tend to land in better basins, but they are poor at the
final descent, which is why every one of them is finished by LSQ. They thus act as good but costly initializers of LSQ, a role a NN could play at a fraction of the cost (\cref{sec:part3}).

\section{Neural-network-assisted optimization}
\label{sec:part3}

\subsection{Training type and recipe}
\label{sec:early}
Here we train a NN that
predicts the modulator settings for a target, either to replace LSQ at a much lower computational cost or to start it for a
more accurate fit.

\textit{Three approaches on equal footing.} We compare three ways of training a network that proposes circuit settings
for a target, each in its base form and under the same conditions: the same residual network (fed the target plus its first 64 Fourier coefficients to ease training), the same 20,000 training spectra (generated in the targets' style but separate from them), the same optimizer (SI Sec.~S4.A), one output, MSE losses only and 6~h on 32 processor cores at $N=8$. Only the training
objective, the loss, differs:
\begin{compactlist}
\item \emph{Setting regression} learns to copy modulator settings found beforehand by LSQ (the best of 8 fits per training spectrum).
\item The \emph{spectral} network (loss on the spectrum) needs no labels: its output passes through the exact, differentiable circuit model, written in
PyTorch \cite{Paszke2019}, and it is trained so that the resulting spectrum matches the target.
\item The \emph{hybrid} adds the two losses, the
spectral one weighted by 4, the best of the weights 1, 4 and 10 (SI Sec.~S4.A).
\end{compactlist}
Each network is scored on
its own and as the start of one LSQ fit. A tandem network \cite{Liu2018}, trained through a
learned forward model, failed. The forward model could not learn the eight-unit circuit (SI Sec.~S4.A).

\begin{figure}[!t]
  \centering
  \includegraphics[width=\columnwidth]{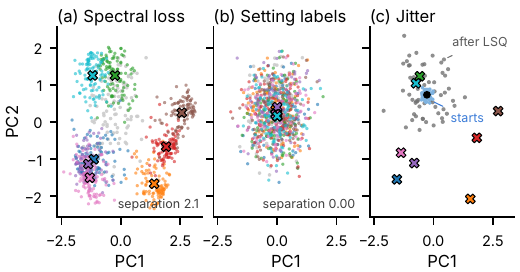}
  \caption{Network outputs before LSQ ($N=8$, 100 targets) on two principal components (PC1, PC2) of the settings.
  Grey: LSQ solutions. (a)~Eight networks trained through the circuit, one colour each. (b)~Eight setting-regression
  networks. Crosses: centres. (c)~One target: 63 starts jittered around a network's output (black
  dot; blue), their LSQ endpoints (grey), and the LSQ endpoints of the eight networks of (a) (crosses).}
  \label{fig:pca}
\end{figure}
\begin{table}[!t]
  \centering
  \caption{Network approaches at $N=8$: median MSE and cost. NN alone: the
  best candidate. + LSQ: one LSQ fit per candidate, the best one polished. Spectral, hybrid and bottom rows: final recipe. Training per method (1-head rows: 64 networks), time per target.}
  \label{tab:early}
  \footnotesize
  \setlength{\tabcolsep}{1.5pt}
  \begin{tabular}{@{}lccccc@{}}
    \toprule
     & \multicolumn{2}{c}{Median MSE} & Training & \multicolumn{2}{c}{Time (core-s)} \\
    \cmidrule(lr){2-3}\cmidrule(lr){5-6}
    Approach & NN alone & + LSQ & (core-h) & NN alone & + LSQ \\
    \midrule
    \textbf{Random LSQ, best of 1} & & \underline{\textbf{1.5E-3}} & 0 & & 3.2 \\
    Setting regression & 1.4E-1 & 1.1E-3 & 220 & 1.0E-3 & 3.2 \\
    \textbf{Spectral, through the circuit} & \underline{\textbf{1.9E-3}} & \underline{\textbf{1.8E-4}} & 192 & 1.0E-3 & 1.9 \\
    Hybrid (settings + spectral) & 7.1E-3 & \underline{\textbf{1.8E-4}} & 220 & 1.0E-3 & 2.1 \\
    Tandem (+ surrogate) & 2.5E-1 & 2.4E-3 & $\le$384 & 1.0E-3 & 2.9 \\
    \midrule
    Several candidates & \multicolumn{5}{c}{best of 64} \\
    \midrule
    Random LSQ, best of 64 & & 3.0E-4 & 0 & & 44 \\
    \textbf{64 1-head hybrid} & 2.9E-3 & \underline{\textbf{6.4E-5}} & 12,316 & 1.0E-1 & 37 \\
    \textbf{64 1-head spectral} & \underline{\textbf{1.1E-3}} & 8.1E-5 & 12,288 & 1.0E-1 & 38 \\
    \textbf{64-comp.\ MDN (final)} & 2.6E-3 & 6.7E-5 & \underline{\textbf{194}} & \underline{\textbf{9.6E-3}} & 42 \\
    \bottomrule
  \end{tabular}
\end{table}

\textit{Families of solutions.} Before LSQ, setting regression lands far from the targets (\cref{tab:early}). Copying degenerate solutions (different settings that give the same spectrum) averages them into settings that reproduce none. A single MZI tuned only by its two couplers shows this averaging (SI
Sec.~S4.B): swapping the couplers leaves the spectrum unchanged, so each target has two mirror solutions. Trained
on these labels, a network outputs their midpoint and fails to learn; trained through the circuit,
it picks one of them (SI Sec.~S4.B). The full circuit behaves in the same way, as \cref{fig:pca} shows by projecting the settings of several networks onto
the two directions along which they vary most (principal components). Each network trained through the circuit commits, depending on its seed, to its own family of solutions, used for every
target (\cref{fig:pca}a); setting-regression networks all collapse onto the average of the LSQ solutions (\cref{fig:pca}b), so they are
not separated at all. We measure this by the separation, the variance between the networks' centres over that around each centre: 2.1 for networks trained through the circuit against 0.00 for setting regression.

\textit{Final recipe.} An edge loss, five times the MSE of
$\mathrm{d}T/\mathrm{d}\lambda$ (SI Table~S4), rewards sharp features and brings the hybrid and the spectral networks to the same level
(\cref{tab:early}). 
Training spectra generated anew at each step bring the network's own output about 4 times closer to the
targets, but matter little after LSQ for spectral networks (SI Sec.~S4.C). With the final recipe, the spectral network used alone, without LSQ, is about as accurate as one LSQ fit started from random modulator settings (\cref{tab:early}), at about 3,000 times lower cost; the hybrid alone is about 4
times less accurate. Both land close enough to a good solution for one LSQ fit to complete the job: at $N=8$, this single start and fit is 8.5 times better than one random start and as good as the best of about 750
random starts (other circuit sizes in SI Fig.~S6).

\subsection{Several candidates per target}
\label{sec:multihead}

\begin{figure}[!t]
  \centering
  \includegraphics[width=\columnwidth]{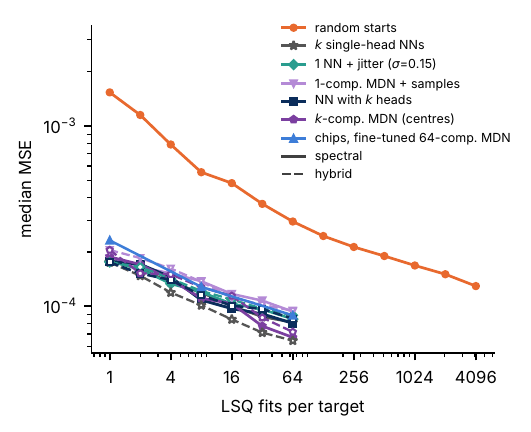}
  \par\vspace{1mm}
  \includegraphics[width=\columnwidth]{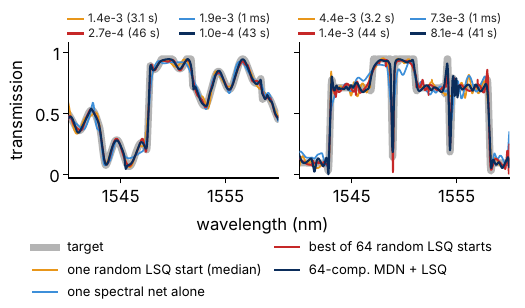}
  \caption{(a)~Median MSE ($N=8$) against the number of LSQ fits per target, one per candidate
  (\cref{sec:multihead}), for different types of candidate warm starts. Networks: seed 0.
  (b)~Two targets of \cref{fig:examples}a fitted by a median random start, one spectral network alone (fastest), the best of 64 random starts and the 64-component MDN with LSQ (final recipe). Labels: MSE (core time per
  target).}
  \label{fig:heads}
\end{figure}

\textit{Multiple candidates.} Random starts keep improving as more are added (\cref{sec:part2}): 64 of them are 5 times
better than one. Here we test whether several network candidates improve the fit in the same way. Several
networks already help before any fit: the best raw output of 64 separately trained spectral single-head networks is 1.4
times better than one random-start LSQ fit, at about 30 times lower cost per target once they are trained
(\cref{tab:early}). We then let the networks propose several starts per target, refine each by one LSQ fit and keep
the best.

\textit{Five ways to make $k$ candidates, from the simplest.}
\begin{compactlist}
\item \emph{Ensemble}: $k$ separately trained single-head
networks.
\item \emph{Jitter}: Gaussian perturbations of one single-head prediction ($\sigma=0.15$).
\item \emph{One-component MDN}: its centre plus samples of its learned Gaussian: like jitter, but the width is predicted for each target
and setting, and training evaluates the spectral loss on samples, which favours centres around which many settings fit,
that is, wide basins.
\item \emph{Heads}: one network with $k$ output heads, trained with a relaxed winner-takes-all loss
\cite{GuzmanRivera2012,Rupprecht2017}: each target trains mainly the head that fits it best (all heads share
$\varepsilon=0.01$ of the loss), so that the co-trained heads specialize in different solutions.
\item \emph{$k$-component MDN}:
the two previous ones combined: $k$ heads, each with a centre, a width per setting and a weight, trained
like the heads; the $k$ centres are the starts.
\end{compactlist}
Heads and $k$-component MDNs are trained for each $k$ (seeds and other circuit sizes: SI Sec.~S4.D).

\textit{Results.}
All five methods give about the same result for spectral and hybrid networks alike (\cref{fig:heads}): at 64 candidates, all lie between $6.4$ and $9.4\times10^{-5}$. The best are 64 hybrid single-head
networks ($6.4\times10^{-5}$), then the 64-component spectral MDN ($6.7\times10^{-5}$). Every network curve improves with the number of candidates, as random starts do, but from a far lower error. With 4 to 16 candidates, it already beats 4,096 random starts. The methods tie because the landscape is rough and degenerate enough that any new start, however it is
made, reaches new basins. \Cref{fig:pca}c shows this for jitter: the perturbed starts stay in a cloud much smaller than
the distance between two networks, yet LSQ spreads them as far apart as the solutions of different networks, about one
in five ending closer to another network's solution than to its own network's. The separation between networks thus
matters little here. \Cref{fig:heads}b shows two example targets fitted by network-based optimization, with pure descent optimization for reference.

\textit{Cost.} The two best chains differ mainly in training. The 64 hybrid networks need 64 trainings and the LSQ
labels (about 12,300~core-hours), while the 64-component spectral MDN needs one training of about 200~core-hours and no labels. Its 64 centres, each refined by one fit, reach $6.7\times10^{-5}$ in 42~core-s per target (\cref{tab:early}): half the error of 4,096 random starts, for 60
times less computation, and its training pays for itself after about 280 targets. It keeps its margin over 64 random starts on 120 hand-drawn targets. The hardest targets stay hard for every method: the network removes the search cost, not the expressivity limit.

\subsection{Calibration to real chip physics}
\label{sec:calib}
\textit{Calibrate once, then fit on computer.} On a chip, every LSQ evaluation is a measurement, so fitting each target on the hardware would cost hundreds of measured spectra. Instead, we measure 800 spectra once to calibrate a model of the chip, fit every target on computer with that model, and apply only the final settings to the fabricated chip. We also ask whether the network, trained on the ideal circuit, loses more on a fabricated chip than random starts do, and whether brief fine-tuning on computer recovers it.

\textit{Test.} We simulate 8 fabricated chips (3 with strong errors) by perturbing the $N=8$ circuit with 73 unknown parameters (phase and coupler offsets, length errors and a loss factor; SI Sec.~S5). Each perturbed circuit plays the true chip. Its model is calibrated by staged LSQ from 800 noisy spectra of it, and every filter fitted on computer is scored on it.

\textit{Results.} The calibrated models reproduce the chips almost exactly. Fitting on them gives the same result as fitting on the true chip (SI Table~S5). Once calibration corrects the phases and couplings, the network trained on the ideal circuit barely needs retraining: one hour of fine-tuning on computer lowers its error on the chips to about 1.26 times that on the ideal circuit (median over the chips; \cref{fig:heads}a, light blue), a gap found to be mainly the chips' intrinsic loss of performance from fabrication variation (SI Sec.~S5). This assumes a model that contains the chip's physics. A model that misses part of it shows this in its calibration residual (SI Sec.~S5).

\section{Conclusion}
\label{sec:conclusion}
We numerically compared programmable photonic circuit architectures for arbitrary spectral filtering, benchmarked optimization methods on them to establish why finding their
modulator settings is hard, and tested how NNs help, used alone at a fraction of the cost of a fit or as
starting points for LSQ. The hybrid MZI--ring cascade gives the best reach per modulator among six circuit
families: its tunable rings make sharp edges, its unbalanced MZIs broad features, and its couplers recombine
both arms instead of losing light. The resonant response of the rings, however, also
makes its landscape degenerate, with many
equally good solutions in isolated basins, so that descent optimizers are limited. Random-start LSQ keeps improving after thousands of random starts.

Used alone, a NN trained through the exact circuit model can match one random-start LSQ fit at
about 3,000 times lower cost, and it also gives LSQ a good starting point: at eight units, one start and one fit reach
$1.8\times10^{-4}$, as good as the best of about 750 random starts.
Several network candidates per target improve the
fit further, and by far more than as many random starts, whichever way they are produced (separate networks, several
heads, an MDN or perturbed predictions): with one fit per candidate, 4 to 16 of them already beat
4,096 random starts, for over 200 times less computation once the network is trained. 
On simulated chips with fabrication variation of known form, a model
calibrated once from 800 measured spectra lets every target be generated offline as accurately as by fitting on the chip itself. Once calibration corrects the phases and couplings, the network trained on the ideal circuit barely needs retraining.

A network serves one circuit and is worth training only where random
starts are costly, as in highly expressive circuits. Degenerate, rough landscapes like this one are common in programmable photonics, so the methods used here could carry over to other circuits and applications.

\section*{Acknowledgment}
Computations were performed on the Hokusai supercomputer of RIKEN. Large language models were used as follows: GPT (OpenAI) generated about half of the target spectra, and Claude (Anthropic) wrote the
generator of the others and of the training spectra (SI Sec.~S1); Claude was also used to write code, run computations
and edit the phrasing of the text. The authors checked all such content and take full
responsibility for it.
The target spectra, the circuit models and the code behind the main results (circuit simulation, optimization, network training and chip calibration) are available on Zenodo at \url{https://doi.org/10.5281/zenodo.24575052}.

\bibliographystyle{IEEEtran}
\bibliography{refs}

\clearpage
\onecolumn
\begin{center}
{\LARGE Supporting Information}\\[2mm]
{\large Arbitrary Spectral Synthesis with Neural-Network-Controlled Photonic Integrated Circuits: A Numerical Study}
\end{center}
\begingroup
\let\newcommand\providecommand
\newcommand{\um}{\,\textmu m}
\newcommand{\nm}{\,nm}
\renewcommand{\thesection}{S\arabic{section}}
\renewcommand{\thesubsection}{\thesection.\Alph{subsection}}
\renewcommand{\thefigure}{S\arabic{figure}}
\renewcommand{\thetable}{S\arabic{table}}
\newcommand{\sfigure}[4][\textwidth]{\begin{figure}[H]\centering\includegraphics[width=#1]{#2}\caption{#3}\label{si:#4}\end{figure}}
\setcounter{section}{0}\setcounter{figure}{0}\setcounter{table}{0}\setcounter{equation}{0}

\bigskip
\noindent Unless stated otherwise: hybrid cascade of Mach--Zehnder interferometers (MZIs) and rings with $N=8$ units, silicon strips with 1~dB/cm loss, targets
scaled by 0.95, 1540--1560\nm{} window, least-squares (LSQ) fits on the 200-point fit grid, the best fit polished on the
$10\times$ grid and scored on the same grid by its mean squared error (MSE). Medians over targets come with their
10th--90th percentiles (p10--p90). Sections, figures and tables of the main text are called main-text Sec.~III-B, Fig.~3
and Table~I.

\section{Methods}
\label{si:sec:methods}

\paragraph{Mode indices.} For the fundamental transverse-electric mode of the strip (Sellmeier indices of Si and
SiO$_2$), the effective-index method and a 2D finite-difference mode solver both give $n_\mathrm{eff}=2.823$ and
$n_g=3.726$ at $\lambda_0=1550$\nm{}. The model uses $n_\mathrm{eff}=2.82$ and $n_g=3.72$ with
first-order dispersion,
\begin{equation*}
  n_\mathrm{eff}(\lambda) = n_\mathrm{eff} + (n_\mathrm{eff}-n_g)\,\frac{\lambda-\lambda_0}{\lambda_0}.
\end{equation*}

\paragraph{Idealizations and ranges.} The loss, 1~dB/cm, acts on
the MZI arms and rings, whose minimum lengths (main-text Sec.~II-A) already hold the heaters. A heater therefore only adds a phase, with no additional length or loss of its own; couplers are lossless and of zero length, and no waveguide joins the units. MZI phases are unbounded during LSQ and started in $[0,2\pi)$; field
couplings span $[0,0.9999]$. A ring of length $L=100$\um{} has a free spectral range (FSR) of $\lambda_0^2/(n_gL)=6.5$\nm{}.

\paragraph{Targets.} The two sets, of 1,024 and 256 targets, are generated the same way: about half were written by a large
language model (GPT) and half by a generator written with Claude, both from hand-drawn examples, and a few were drawn by hand.
Between them they cover pass and stop bands, notches, steps, Gaussian peaks, sinusoids, free-form shapes through control points
and their mixtures. The 128 targets used in some supplementary studies are part of the 1,024. The 256 are used only for choices; those checked again on the 1,024 (the length set, the edge-loss and hybrid weights) stay the best there. Every target is computed at the
points of each grid from its own definition, never interpolated from a coarser array, and none is used to directly train a network.
The training spectra come from the same Claude generator, with other random draws (none of the 1,024 targets equals one of
the 20,000 fixed training spectra).

\paragraph{Exact Jacobian.} The transmitted field is $E_t = u^\top M_N\cdots M_1 v$, and its derivative with respect to a
setting $x$ in block $b$ is $\partial E_t/\partial x = u_b^\top (\partial M_b/\partial x)\, v_b$: one forward pass gives the
fields $v_b$ entering every block, and one backward pass the adjoint fields $u_b$. It agrees with finite differences to $10^{-7}$, with loss.
The other circuit families use a generic netlist engine with the same exact Jacobian.

\paragraph{Fitting and grids.} LSQ uses SciPy's default tolerances. A best-of-$k$ value splits the random starts of a target into separate
groups of $k$, keeps the best fit of each group and averages over the groups. The fit and $10\times$ grids have 200 and
1,991 points. Weakly coupled rings make resonances of
a few~pm that fall between the fit points (Fig.~\ref{si:sfig:ripple});
this hidden ripple makes 49\% of best-of-64 fits
more than twice as bad on the $10\times$ grid as on the fit grid. The $10\times$ polish (another 200 calls) removes it
and lowers the median error 1.8 times.
The polish keeps the order of the starts (median Spearman $\rho$ between fit-grid and
polished errors 0.73 for random and 0.91 for network starts): the winner picked on the fit grid ends a median 1.09
(random) and 1.00 (network) times the best polished error over all starts.

\sfigure{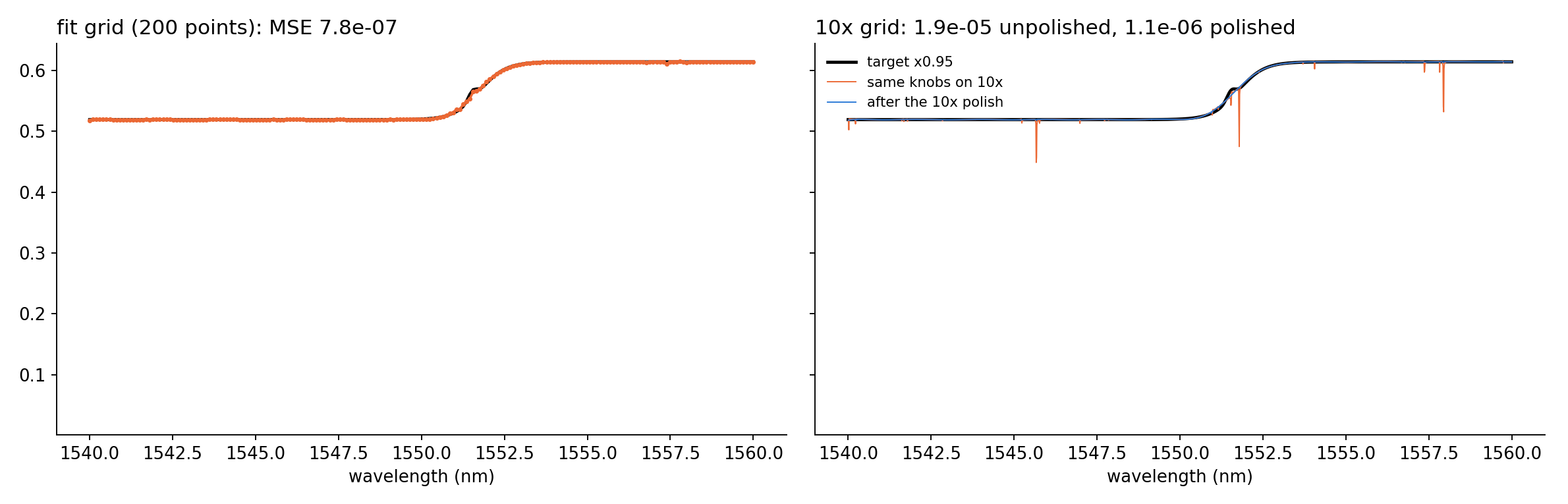}{Hidden ripple: a fit that is excellent on the fit grid (left) shows narrow resonances
between the fit points on the $10\times$ grid (right), which the $10\times$ polish removes.}{sfig:ripple}

\paragraph{Statistics and cost.} Confidence intervals are bootstrap 95\% intervals over 1,000 resamples of the
targets, and paired comparisons also give the share of targets each method wins. At $N=8$ on one core, a capped fit (200
calls) costs 0.66~core-s, the $10\times$ polish 2.1~core-s, and one Jacobian as much as 6.8 function calls.

\paragraph{Implementation and computing.} Every LSQ fit, polish and reported MSE uses a double-precision NumPy model
with the analytic Jacobian. Training through the circuit and ranking raw network outputs use a batched single-precision
PyTorch model of the same equations, differentiated automatically (propagation phases computed in double precision and
wrapped before the cast). Everything ran on the processors of RIKEN's
Hokusai supercomputer (112-core nodes, Intel Xeon CPU Max 9480), without graphics processing units. Each fit runs on one core and network
inference on one thread; the times of main-text Table~I are median core-seconds per target, one target at a time. With
targets batched, a network pass takes $7.0\times10^{-5}$ to $1.2\times10^{-2}$~s per target. The whole study, including
exploratory runs, used about 270,000 core-hours.

\section{Circuit architecture}
\label{si:sec:arch}

\subsection{Circuit families}
\label{si:sec:families}
Each family was run with several sets of physical parameters; Table~\ref{si:stab:sets} lists them and the set chosen. The meshes use tunable couplers, which make them two to four times better than fixed 50:50 couplers
at similar modulator counts; their three delay sets give nearly the same error. With two tunable rings in each branch MZI, the binary tree's
error drops four to five times at every size but stays about seven times above the cascade at the same modulator count.

\begin{table}[H]
\centering\small
\caption{Sets screened per family, 256-target set, best of 64 random starts. The cascade, already ahead with its first sets, was refined over 66 (Fig.~\ref{si:sfig:phys}a). Spread (standard deviation across sets) and last column (main-text Fig.~2b): at the largest size.}
\label{si:stab:sets}
\setlength{\tabcolsep}{4pt}
\begin{adjustbox}{max width=\linewidth}
\begin{tabular}{@{}llllcl@{}}
\toprule
Family & Sets & What differs & Chosen & Spread & Test median (modulators)\\
\midrule
Hybrid cascade & 66 & ring lengths $\times$ delay schedules & short rings, linear delays & $\pm$16\% & $1.50\times10^{-4}$ (49)\\
MZI lattice & 3 & arm delays: cascade's, random, geometric & random & $\pm$7\% & $4.13\times10^{-4}$ (57)\\
Ring-only chain & 3 & ring lengths: cascade's, linear, random & random & $\pm$2\% & 0.259 (56)\\
Binary tree & 3 & as for the lattice & geometric (random: 1.2$\times$ better) & $\pm$19\% & $6.99\times10^{-3}$ (45)\\
\quad with rings & 3 & as for the lattice & geometric (within 4\% of the best) & $\pm$10\% & $1.51\times10^{-3}$ (77)\\
Clements mesh & 3 & as for the lattice & random & $\pm$16\% & $1.80\times10^{-3}$ (60)\\
Reck mesh & 3 & as for the lattice & random & $\pm$6\% & $3.65\times10^{-4}$ (60)\\
\bottomrule
\end{tabular}
\end{adjustbox}
\end{table}

\paragraph{Cascade against lattice.} With 28 units, 3.5 times the 8 units of the cascade, the lattice still ends 2.7
times above it (Table~\ref{si:stab:sets}). More random starts keep improving the cascade (median MSE 3.0, 1.7 and
$1.50\times10^{-4}$ at 64, 1,024 and 2,048 starts) but barely the lattice (4.8, 4.2 and $4.1\times10^{-4}$). At $N=8$,
5\% of the cascade's starts end within twice the per-target best, against 66\% for the lattice and 99\% for the ring
chain.

\subsection{Physical parameters of the final circuit}
\label{si:sec:final}
The chosen set, the best of the 66, has short rings and a linear delay schedule. In unit $n$
($n=1$--8), ring~1 is $L_{r1}=100$, 108, 104, 112, 102, 110, 106 and 114\um{} long (100 to 114\um{} in steps of 2\um{}, with
neighbouring units at least 4\um{} apart), ring~2 is 5.5\um{} longer, and the arm-2 delay is $L_2=10.8\,(n-1)$\um{}, from 0
to 75.6\um{}. Fig.~\ref{si:sfig:phys} shows
the screens behind main-text Sec.~III-B.
Consecutive units share one coupler: two directly consecutive couplers act as one, so a second coupler would add a
modulator but no new responses, only degeneracy. The 66 screened sets combine ring-length patterns with delay schedules
(ramps, zigzags, alternating, low or high average, geometric, vernier-like and random), each scored by the best of 64
starts at $N=4$ and 8. The winner reaches 0.73 ($N=4$) and 0.67 ($N=8$) times the median error
of the 66 sets (Fig.~\ref{si:sfig:phys}a), and the chosen set also ranks first among 22 of these sets on the 1,024 targets.
Periodic MZI phases beat phases bounded to $[0,\pi]$ by 21\%, and periodic ring phases would gain about 7\%. At $N=8$, with the same number of points, the median error is $5.3\times10^{-5}$ over 10\nm, $3.0\times10^{-4}$ over 20\nm{} and $1.1\times10^{-3}$ over 40\nm{} (Fig.~\ref{si:sfig:phys}b). Loss between 0 and
1~dB/cm makes no difference, and 3~dB/cm doubles the error (Fig.~\ref{si:sfig:phys}c). The silicon nitride version
($n_\mathrm{eff}=1.80$, $n_g=2.05$, 0.1~dB/cm, lengths scaled by 1.81 to keep the FSRs) is 1.2--1.4 times worse.

\sfigure{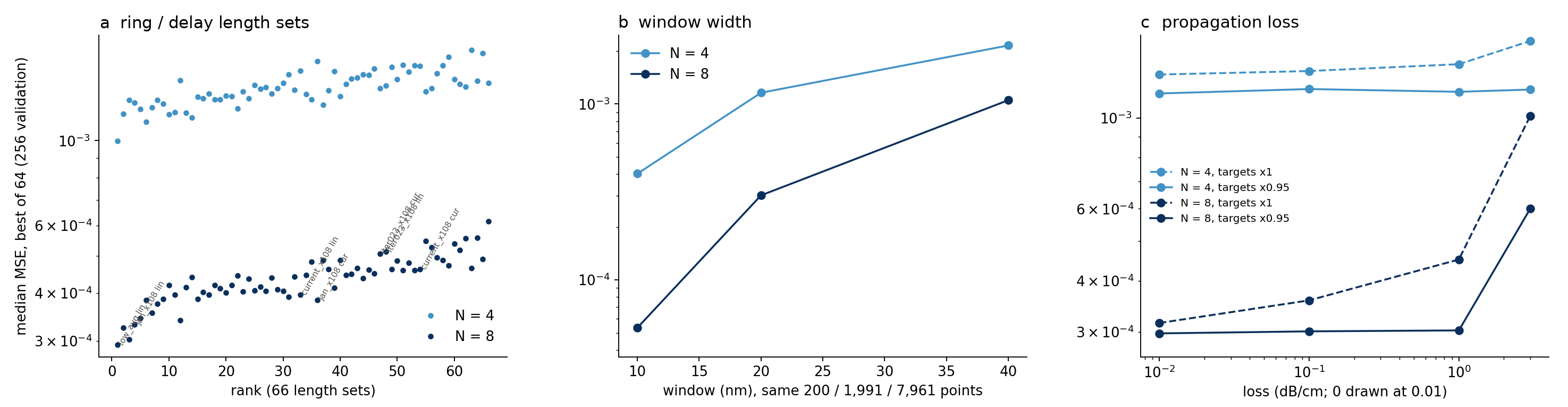}{Final circuit, best of 64 random starts. (a)~The 66 length sets ranked at $N=4$ and 8, 256-target set. (b)~Window width, same number of points. (c)~Propagation loss, with and without the 0.95 target scaling. (b, c)~1,024 targets.}{sfig:phys}

\subsection{Filters in the dB scale}
\label{si:sec:db}
The dB error is computed on the $10\times$ grid from $10\log_{10}\max(T,10^{-4})$, so $-40$~dB is the floor of the metric. A stopband is any part of a target below $-10$~dB (627 of the 1,024 targets have one), and its error is the mean absolute dB error over it. Two objectives, tuned on the 256-target set, bring the dB scale into LSQ: residuals in dB ($\epsilon=10^{-4}$), and a mixed residual, the linear one plus 0.05 times the dB one. Each polishes its winner with its
own objective. Table~\ref{si:stab:objective} compares them at 64 starts. With 2,048 starts, the polished winner reaches a
median root-mean-square (RMS) dB error of 0.28~dB with dB residuals (linear MSE $8.3\times10^{-4}$, stopband error
0.95~dB) and 0.32~dB with the mixed objective ($3.4\times10^{-4}$, 1.4~dB).

\textit{Deep stopbands.} Among the 1,024 targets, 363 go below $-30$~dB, most of them down to the $-40$~dB floor.
On these, dB residuals with 2,048 starts give a median RMS dB error of 1.55~dB and a stopband error of 1.54~dB, and at
the target's deepest point the fit reaches a median $-29.7$~dB ($-40.0$ to $-20.6$~dB from p10 to p90): the best tenth reaches the floor, and a typical fit stops about 10~dB short of it. The linear objective reaches only $-14.8$~dB there. The
circuit can therefore produce stopbands below $-30$~dB when a dB term is in the objective; how deep a fabricated filter
goes then depends mostly on fabrication.

\begin{table}[H]
\centering\small
\caption{Fitting objective at $N=8$, best of 64 random starts, 1,024 targets: median linear MSE and RMS dB error
(paired ratio to the linear objective), share of stopbands within 1, 3 and 6~dB, and cost.}
\label{si:stab:objective}
\begin{tabular}{@{}lcccc@{}}
\toprule
Objective & Linear MSE & RMS dB error & Within 1 / 3 / 6 dB & Core-s per target\\
\midrule
Linear (main text) & $3.0\times10^{-4}$ (1) & 0.53 (1) & 20 / 42 / 59\% & 42\\
dB residuals & $1.33\times10^{-3}$ (2.5) & 0.37 (0.66) & 45 / 79 / 94\% & 43\\
Mixed & $6.1\times10^{-4}$ (1.4) & 0.40 (0.71) & 36 / 65 / 89\% & 48\\
\bottomrule
\end{tabular}
\end{table}

\subsection{Target difficulty and the limits of the circuit}
\label{si:sec:difficulty}
\paragraph{Difficulty.} Each target on the $10\times$ grid (1,991 points) is detrended by removing the straight line through its end
points and its mean. With $U$ the real Fourier transform of the result, $p_m=|U_m|^2$ for the 995 non-constant
modes $m=1,\ldots,995$,
$q_m=p_m/\sum p$ and $H=-\sum_m q_m\ln q_m$, $e^{H}$ is the effective number of Fourier modes.
Main-text Fig.~3 ranks
targets by $\sigma^2e^{H}$, with $\sigma^2$ the variance of the detrended target, and so does Fig.~\ref{si:sfig:frontier}.

\paragraph{Limits.} From $N=2$ to 8 the median error falls about 470 times (paired, best of 2,048 random starts) for the simplest tenth of the targets
but only about four times for the most complex tenth. At $N=8$, 2,048 instead of 64 random starts lower the
median error 3.7 times for the simplest tenth but only 1.2 times for the most complex tenth, so the error left on the
hardest targets comes mostly from the circuit rather than from the optimizer. The complexity that half of the targets reach at a given error grows quickly up to
$N\approx8$ and slowly beyond (Fig.~\ref{si:sfig:frontier}).

\sfigure[0.6\textwidth,trim=0 15 548 28,clip]{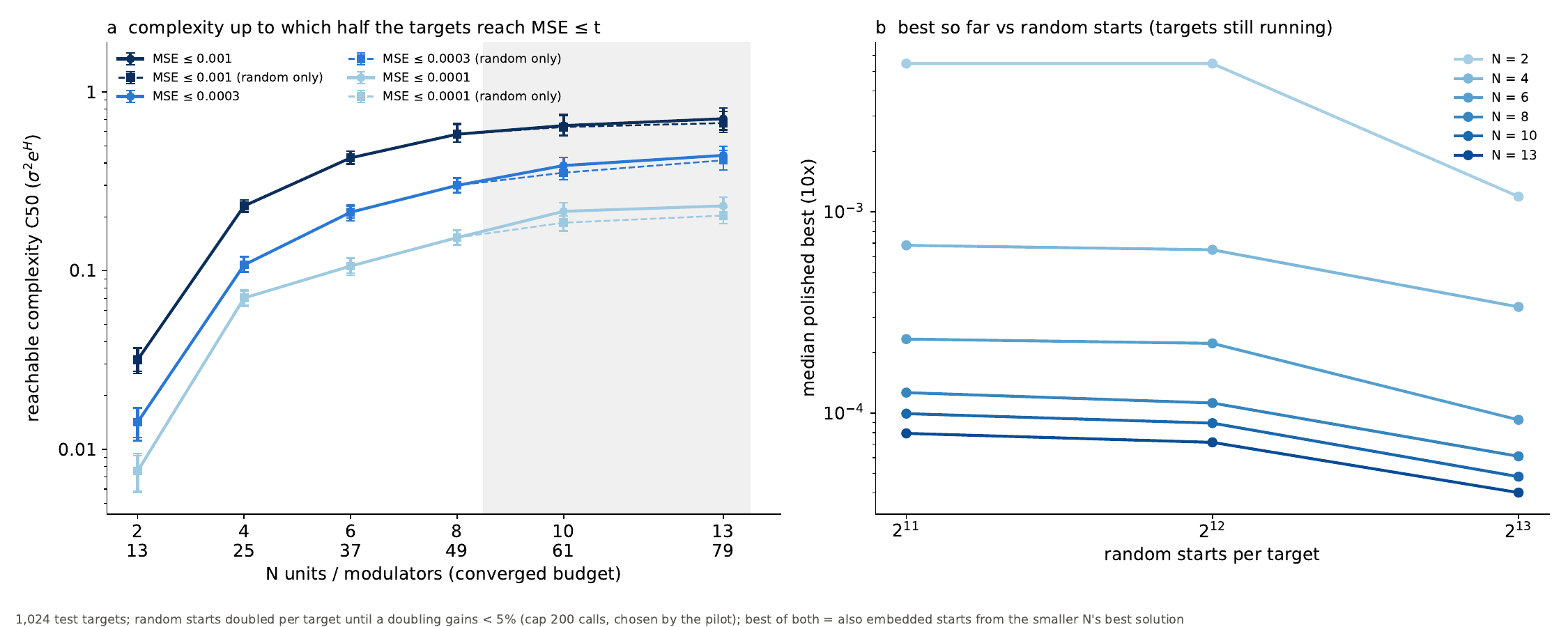}{Complexity reached by half of the targets at each MSE threshold; random starts doubled until a doubling gains under 5\%; solid: also starts from the smaller $N$.}{sfig:frontier}

\section{Numerical optimization}
\label{si:sec:optim}

\paragraph{Landscape.} For each of the 1,024 targets at $N=8$, we call a minimum good when its fit-grid MSE is
within twice the best of 4,096 random starts. Two good minima are distinct when their settings differ by more than 0.05
RMS over 56 features that describe a setting without its periodicity: for each unit, $\cos\varphi_1$, $\sin\varphi_1$,
$\varphi_{r1}/\pi$, $\varphi_{r2}/\pi$ (ring phases wrapped into one period) and the couplings $k_0$, $k_1$ and $k_3$. The
number of distinct good minima keeps growing with the number of random starts (Fig.~\ref{si:sfig:minima}a). To test
whether two good minima share a basin, the error is evaluated at 25 evenly spaced points on the straight line between
them, phases taking the shorter way round, from each target's best minimum to its next seven distinct good minima (5,813
pairs). On every line the error rises above twice its value at the worse end, by a median factor of 760, so no two of
these minima share a basin. The pairs lie a median 0.66 apart in the features, 13 times the threshold for distinct
minima, yet their spectra differ by a median of only 0.028 RMS (Fig.~\ref{si:sfig:minima}b).

\begin{figure}[H]
\centering
\begin{minipage}[t]{0.47\textwidth}\small(a)\\[-2pt]
\includegraphics[width=\linewidth,trim=0 0 772 22,clip]{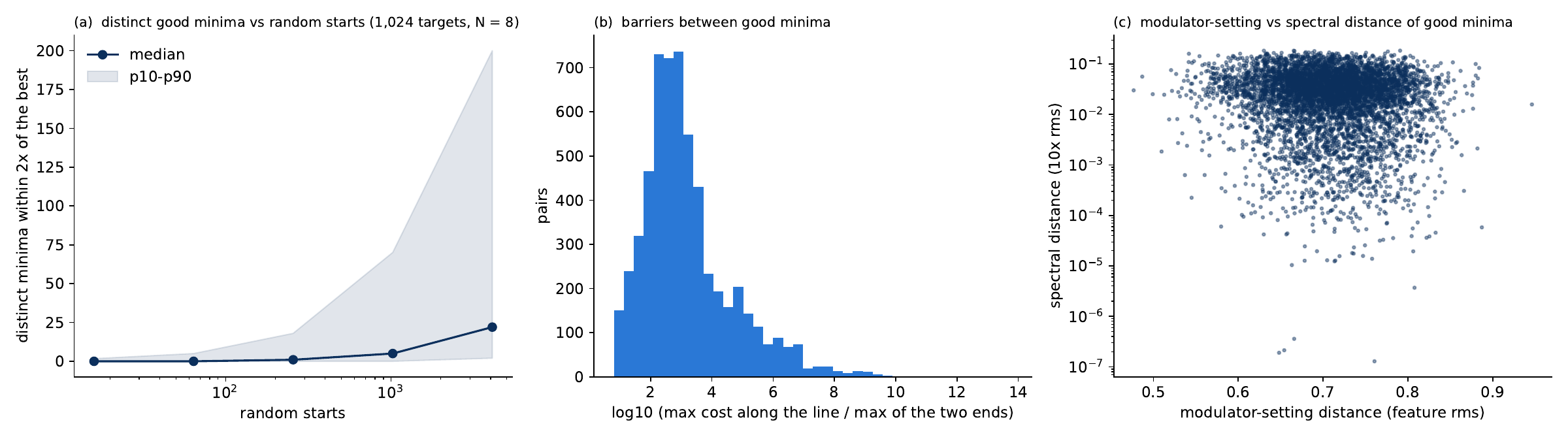}\end{minipage}\hfill
\begin{minipage}[t]{0.47\textwidth}\small(b)\\[-2pt]
\includegraphics[width=\linewidth,trim=765 0 0 22,clip]{S13_landscape_test1024_v1.pdf}\end{minipage}
\caption{Landscape at $N=8$, 1,024 targets. (a)~Distinct good minima against random starts. Shading: p10--p90. (b)~Distance between the settings against distance between the spectra (RMS) for pairs of good minima.}
\label{si:sfig:minima}
\end{figure}

\paragraph{Benchmark protocol.} The descent methods are LSQ with the trust-region reflective (TRF) or dogbox method, the bounded limited-memory Broyden--Fletcher--Goldfarb--Shanno method (L-BFGS-B), Powell's method and Adam; the metaheuristics are basin hopping and the evolutionary and swarm methods: a genetic algorithm (GA), memetic particle swarm optimization (PSO), differential evolution (DE) and the covariance matrix adaptation evolution strategy (CMA-ES). All methods start from random settings, with the same ranges and
parametrization (Table~\ref{si:stab:optimizers}). In the equal-evaluation benchmark, each target gets the calls of 64 capped
LSQ fits: descent methods and basin hopping run as the best of 1, 4, 16 and 64 starts (Adam and basin hopping: runs sharing the same
core-seconds), and the other metaheuristic methods run once and are finished by one LSQ fit from their best-so-far snapshot at 200,
800, 3,200 and 12,800 calls. With two other sets of starts, the ranking does not change. In the converged
benchmark (main-text Fig.~4b), every method runs from the same 64 random starts per target until it stops, and evolutionary and swarm
runs are then finished by LSQ. A run stops when its best-so-far error improves by less than 1\% over the last
$\max(2{,}000$ evaluations, 30\% of its evaluations, 30 generations$)$; when the method's own convergence test ends it
(SciPy's tolerances, or the built-in stop of \texttt{cma} for CMA-ES); or at a cap of $10^6$ evaluations for the GA and
CMA-ES and $2\times10^5$ for the others. Most runs stop by the 1\% rule; dogbox and Powell end mostly on their own
tolerances, and only the GA mostly reaches its cap. Evolutionary and swarm methods are thus handed over to LSQ when they stop
improving, for the best run of each target after a median of 6 (DE), 11 (memetic PSO), 72 (CMA-ES) and 374~core-s (GA);
the dots in main-text Fig.~4b mark these times on the median curves. Run on to 3,000 calls, an LSQ fit ends a median 5\%
below its error at the 200-call cap.

\begin{table}[H]
\centering\footnotesize
\setlength{\tabcolsep}{3pt}
\caption{Optimizers at $N=8$, 1,024 targets (protocol in the text). Calls: per run, or median at the stop (converged). Ratio: median over targets of the best result over that of the best of 64 capped LSQ fits ($10\times$ grid, $3.0\times10^{-4}$). In brackets: the method alone. Converged: fit grid, as in main-text Fig.~4b. Stop: share of runs ended by the 1\% rule / their own test / the cap. MSE: best of 64 runs after the $10\times$ polish. Core-s: median per run.}
\label{si:stab:optimizers}
\begin{tabular}{@{}>{\raggedright\arraybackslash}p{2.0cm}>{\raggedright\arraybackslash}p{4.3cm}llllllll@{}}
\toprule
 & & \multicolumn{2}{c}{Equal evaluations} & \multicolumn{6}{c}{Converged}\\
\cmidrule(lr){3-4}\cmidrule(l){5-10}
Optimizer & Settings & Calls & Ratio & Cap & Calls & Stop (\%) & MSE ($10^{-4}$) & Ratio & Core-s\\
\midrule
LSQ (TRF) & SciPy \texttt{least\_squares}, trust-region reflective, exact Jacobian & 200 & 1 & $2\times10^5$ & 2,900 & 79 / 20 / 1 & 2.56 & 0.85 & 5.4\\
\leavevmode LSQ (TRF), FD & \leavevmode The same, finite-difference Jacobian & -- & -- & $2\times10^5$ & 2,900 & 79 / 20 / 1 & 2.53 & 0.79 & 30\\
LSQ (dogbox) & SciPy \texttt{least\_squares}, dogbox, exact Jacobian & 200 & 1.63 & $2\times10^5$ & 2,500 & 36 / 63 / 1 & 3.78 & 1.15 & 4.2\\
L-BFGS-B & SciPy \texttt{minimize}, exact gradient $J^\top r$, ftol $10^{-12}$, gtol $10^{-8}$ & 200 & 1.50 & $2\times10^5$ & 5,900 & 81 / 14 / 5 & 2.55 & 0.76 & 7.8\\
Powell & SciPy \texttt{minimize}, Powell, xtol = ftol = $10^{-6}$ & 2,000 & 1.73 & $2\times10^5$ & 8,000 & 3 / 97 / 0 & 4.91 & 5.85 & 2.7\\
Adam & PyTorch Adam on the settings through the differentiable model, learning rate 0.1 & shared & 2.0 & $2\times10^5$ & 3,400 & 100 / 0 / 0 & 3.51 & 1.49 & 18.5\\
Basin hopping & SciPy \texttt{basinhopping}, local step LSQ (TRF, 200 calls), kick $0.2\times$ box width & shared & 1.00 & $2\times10^5$ & 3,500 & 100 / 0 / 0 & 1.84 & 0.60 & 6.6\\
GA & pymoo GA, population 100; 128 generations with equal evaluations & 12,800 & 1.90 (21) & $10^6$ & $10^6$ & 23 / 0 / 77 & 1.96 & 0.44 & 382\\
Memetic PSO & 64 particles (200 iterations with equal evaluations), $w=0.72$, $c_1=c_2=1.49$; LSQ (40 calls) on the best 3 every 25
iterations or after a 25-iteration stall & 12,800 & 2.23 (6.2) & $2\times10^5$ & 12,800 & 96 / 0 / 4 & 2.01 & 0.57 & 12.0\\
DE & SciPy \texttt{differential\_evolution}, no polish, deferred updating; 64 iterations with equal evaluations & 12,800 & 2.03 (151) & $2\times10^5$ & 14,000 & 92 / 0 / 8 & 1.68 & 0.50 & 11.7\\
CMA-ES & \texttt{cma}, $\sigma_0=0.25$ on normalized settings, default population & 12,800 & 1.74 (8.5) & $10^6$ & 91,000 & 73 / 26 / ${<}1$ & 1.80 & 0.46 & 47.7\\
\bottomrule
\end{tabular}
\end{table}

\section{Neural-network-assisted optimization}
\label{si:sec:nn}

\subsection{Base networks}
\label{si:sec:base}
\paragraph{Recipe details.} The trunk is an input projection, 6 pre-norm residual blocks of width 512 and a final layer
norm, trained with AdamW. The input is the target on the fit grid plus its first 64 Fourier coefficients, an extra view of the target given to ease training (the loss uses the spectrum only). Outputs are
mapped into the setting ranges: MZI phases as a $(\cos,\sin)$ pair, ring phases and couplings through sigmoids. AdamW uses a learning rate of $10^{-3}$, a
weight decay of $10^{-5}$, batches of 256 and gradient clipping at 1. The 20,000
training spectra follow the style of the targets (control-point and hand-drawn-style shapes) and are
distinct from them. All of them train the network; the 256-target set serves as validation (checkpoints and hyper-parameters), and every result is on the 1,024-target set. Setting labels are encoded as features: $\cos$ and $\sin$ of the three phases of each unit, and its
couplings. The hybrid's spectral weight $\lambda=4$ is the best of those tested (Table~\ref{si:stab:nn}). The tandem's forward surrogate has
the same trunk (features to the 200-point spectrum, sigmoid output) and is trained for up to 6~h on random settings before the
inverse network is trained through it for 6~h.

\paragraph{Why the tandem fails.} The surrogate does not learn the eight-unit circuit: its output collapses to the mean
spectrum, whose error it matches to within 1\%. It learns one or two units, and partly four, but no variant helps at
$N=8$: a linear output, a lower learning rate, raw setting inputs, a wider network, or a surrogate built like the circuit,
one small network per unit multiplied in order. 

\begin{table}[H]
\centering
\caption{Training elements added alone to the pure spectral network ($N=8$, one output): paired median ratio of the error after LSQ with the element
to that without (below 1, the element helps).}
\label{si:stab:nn}
\footnotesize
\begin{tabular}{@{}>{\raggedright\arraybackslash\leavevmode}p{0.62\linewidth}>{\raggedright\arraybackslash\leavevmode}p{0.34\linewidth}@{}}
\toprule
Change & Effect \\
\midrule
 Seed-to-seed noise & about 1.2 \\
\multicolumn{2}{@{}l}{\emph{Added alone to the pure spectral network (for several weights, the best one)}} \\
Edge loss & 0.21 \\
Jittered grid & 0.68 \\
Spectra generated on the fly & 1.00 \\
Setting labels (hybrid), $\lambda=4$ & 0.64 ($\lambda=1$, 10: 0.73, 1.03) \\
\bottomrule
\end{tabular}
\end{table}

\subsection{Degenerate solutions in one MZI}
\label{si:sec:mzi}
A single unbalanced MZI tuned only by the field couplings $k_0$ and $k_4$ of its two couplers (lossless
arms with length difference $\Delta L$, MZI phase zero) transmits
\begin{equation*}
  T(\lambda) = \left|\,t_0 t_4\, e^{-i\beta\Delta L} - k_0 k_4\,\right|^2
             = c - d\cos\beta\Delta L, \qquad c = t_0^2t_4^2 + k_0^2k_4^2,\quad d = 2\,t_0t_4\,k_0k_4,
\end{equation*}
with $t=\sqrt{1-k^2}$. It depends on the couplers only through $t_0t_4$ and $k_0k_4$, so swapping the two couplers is an
exact symmetry for any loss or dispersion. Exchanging $t$ and $k$ on both couplers is a second symmetry, exact only for
equal arm loss (1~dB/cm breaks it only slightly); power couplings $\kappa=k^2\le0.5$ remove it. Every
spectrum then has exactly two solutions, mirror images across the line $k_0=k_4$. A multilayer perceptron (200 inputs,
three hidden layers of 256, sigmoid outputs) with one or two heads is trained on fresh random settings, on setting labels or with the spectral loss, with a winner-takes-all minimum over heads.

\paragraph{Setting labels.} One head converges to the midpoint $m=(k_0+k_4)/2$ on both couplers, on the symmetry line,
which reproduces neither solution (Fig.~\ref{si:sfig:mzi}a). Two heads recover both solutions, one each, since each label trains only the nearest head; without the limit
$\kappa\le0.5$, four solutions exist and four heads would be needed.

\paragraph{Spectral loss.} A single head fits almost exactly (Fig.~\ref{si:sfig:mzi}b). It never averages: it commits to
one branch, always the same. Without repulsion, two such heads find both solutions for only 6\% of the targets: only the winning head is trained on each target. A fixed repulsion, which pushes the losing head away from the winner, raises this to 15\%, and a repulsion that fades out during training, with the loss averaged over both heads, to 96\%, with the targets still fitted almost exactly. In the full MZI--ring circuit, repulsion (strength $3\times10^{-4}$, width $\sigma^2=0.05$) has no such effect: removing it or making it stronger changes the result by at most 8\%, probably because nonlinearity and high degeneracy let each branch train separately anyway. 

\paragraph{Hybrid.} Adding the setting labels to the spectral loss, each label training the nearest head, gives
both: two heads find both solutions for almost every target and still fit almost exactly (Fig.~\ref{si:sfig:mzi}). In the full circuit, where
competing solutions are mostly unrelated basins, heads trained on setting labels end 3--4 times worse than heads
trained through the circuit, and hybrid heads, each label training the best-fitting head, end level with spectral ones (main-text Fig.~6).

\begin{figure}[H]
\centering
\includegraphics[width=0.7\textwidth,trim=0 40 0 22,clip]{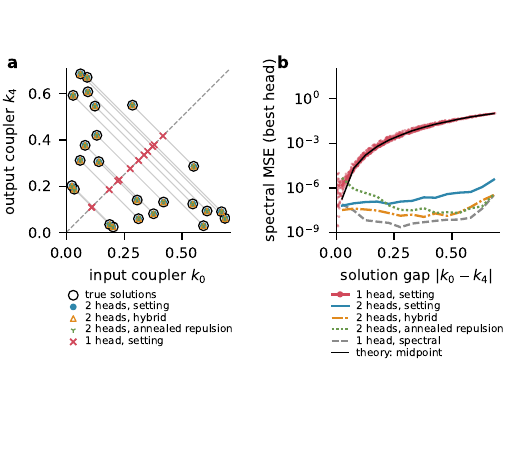}
\caption{Single MZI with settings $k_0$, $k_4$ (lossless, power couplings $\le0.5$). (a)~Setting plane, 12 random targets: the two exact solutions (circles, joined across the symmetry line, dashed) and the output of each model. (b)~Spectral MSE of the best head against the gap $|k_0-k_4|$ (4,000 targets). Lines: medians per bin. Dots: single targets, setting-label head. Black: theory for the midpoint.}
\label{si:sfig:mzi}
\end{figure}

\subsection{Final recipe}
\label{si:sec:recipe}
\paragraph{Elements.} Besides the edge loss (weight 5, the best of 2, 5 and 10 tested, all within seed noise), the final recipe uses a training grid
shifted at each step by a random fraction of a grid step (against hidden ripple), and training spectra generated on the
fly (each batch 256 new spectra: 50\% control-point, 20\% hand-drawn-style and 30\% made by the circuit from random settings;
hybrid networks add 64 labelled spectra). Trained instead on the fixed 20,000 spectra, the spectral network's raw
output is about 4 times worse, but after LSQ spectral networks change by at most about 15\% either way, while hybrid
networks become about 1.4 times worse.

\paragraph{Worth of one learned start.} The worth (Fig.~\ref{si:sfig:worth}) grows with the circuit: for one or two
units, a few tens of random starts reach the floor that every method shares, while from six units on, one learned start
replaces hundreds to thousands, about 750 at $N=8$. At $N=13$, the 64 heads beat the best of 16,384 random starts by a factor of about 2 with 256 times fewer fits.

\sfigure[0.55\textwidth]{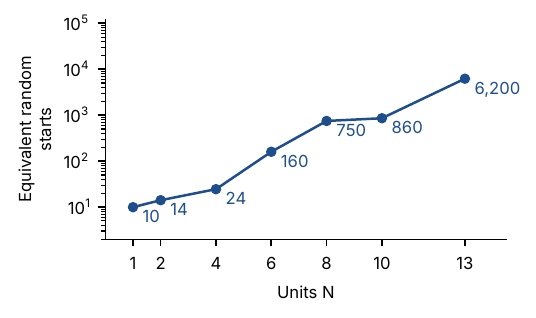}{Worth of one learned start: the number of random-start LSQ fits whose best-of-$k$ median equals that of one single-head network start refined by one LSQ fit (1,024 targets).}{sfig:worth}

\subsection{Several candidates per target}
\label{si:sec:candidates}

\paragraph{Mixture density networks (MDNs).} With a centre (the 49 settings, through the output maps of the heads), a width
per setting and a weight, each component has 99 outputs against 49 per head. Starts sampled from the
components are worse than the centres. The one-component network gives its centre plus up to 255 samples; ranking
1,024 samples by one circuit evaluation each does no better, and even with 256 starts it stays at or slightly behind
jitter. Fixed widths do not reproduce the learned ones:
64-head networks trained with fixed Gaussian output noise at the widths of the 64-component MDN stay within 6\% of plain
64-head networks of the same seed at every $k$.

\paragraph{Training seeds.} Every network of main-text Fig.~6 has three seeds, and the figure shows seed~0; at the other circuit sizes, multi-head and multi-component networks are trained with $k=1$
and 64 only; random starts and the ensemble of single-head networks involve no seed choice. At 64 candidates, the three
seeds of each network lie within about 12\% of each other, except for jitter (23\%): jitter depends on the network it
perturbs, and around seeds 1 and 2 it falls further behind the 64 heads.

\section{Calibration to real chip physics}
\label{si:sec:calib}

\paragraph{Perturbed chips.} Each $N=8$ chip has 73 unknown parameters: a phase offset, uniform in $[0,2\pi)$, on each
MZI and each ring (24); an offset $\theta_\mathrm{off}$, uniform in $[0,2\pi)$, on the phase shifter of each of the 25
tunable couplers, whose field coupling is $k=|\sin((\theta+\theta_\mathrm{off})/2)|$, so that every coupler still reaches
zero and full coupling within one period of its command; a scale error on the 16 ring and 7 delay lengths, and so on the
FSRs, drawn from $\mathcal N(0,0.002^2)$ ($0.005^2$ for strong errors); and a loss factor $\max(0,1+\mathcal N(0,0.3^2))$
multiplying the 1~dB/cm. Eight chips are drawn: five with nominal errors (n0--n4) and three with strong errors (s0--s2).
LSQ runs in the model's effective coupling and converts it to commands with that model's offsets.

\paragraph{Calibration.} Each chip is measured $M=800$ times with Gaussian noise ($\sigma=0.005$) on the fit grid,
most spectra driving one coupler or one unit at a time. The model is fitted by LSQ, unit by unit and then jointly, with new
starts until its fit residual reaches the noise floor ($<1.1\times0.005$ RMS), and checked on 100 held-out settings.

\paragraph{Test.} The same 1,024 targets as in main-text Fig.~6 (random starts: the first 256) are scored on the true chip (Table~\ref{si:stab:calibration}). LSQ runs on the true chip (Oracle) or on the calibrated model (Calibrated), from
64 starts given by the network trained on the ideal circuit (Net-ideal), or by that network fine-tuned for 1~h more (32 cores)
through the true chip (Net-true) or through the calibrated model (Net-cal), which needs no further measurement.

\paragraph{Results.} All 8 chips reach the noise floor. On five, the parameters are recovered almost exactly (Table~\ref{si:stab:calibration}); the other three (n1--n3) stop in a nearby minimum whose prediction error stays below the noise. Fitting on
the calibrated model is as good as fitting on the true chip (paired ratio 1.01), and Net-cal is 3\% behind Net-true. On the true chip, fine-tuning takes the median over the 8 chips from 1.43 to 1.20 times the ideal-circuit median, and on the calibrated model from 1.53 to 1.26 times. This gap is mostly the chips' own: random starts lose 14\% on the same chips (1.07--1.22 per chip, first 256 targets), and the per-chip gap follows the drawn loss factor (Spearman 0.83; n0, with 1.7 times the nominal loss, is the worst at 1.95).

\begin{table}[H]
\centering
\caption{The 8 chips (n: nominal, s: strong errors). Calibration: RMS error of the 49 fitted offsets, as a fraction of each knob's range. Median MSE:
LSQ from 64 Net-ideal starts, 1,024 targets (ideal circuit: 6.71). Unmodelled physics: paired median ratio to the Oracle, 256 targets.}
\label{si:stab:calibration}
\footnotesize
\begin{tabular}{@{}lccccc@{}}
\toprule
 & Calibration & \multicolumn{2}{c}{Median MSE ($10^{-5}$)} & \multicolumn{2}{c}{Unmodelled physics} \\
\cmidrule(lr){3-4}\cmidrule(l){5-6}
Chip & ($10^{-5}$) & Oracle & Calibrated & Plain model & Extended model \\
\midrule
n0 & 1.4 & 16.4 & 15.9 & 38 & 1.32 \\
n1 & 7.7 & 9.39 & 9.23 & 69 & 1.59 \\
n2 & 21 & 11.4 & 11.5 & 201 & 175 \\
n3 & 5.4 & 8.52 & 9.02 & 161 & 150 \\
n4 & 1.3 & 9.82 & 9.87 & 55 & 1.23 \\
s0 & 1.3 & 9.07 & 9.74 & 265 & 244 \\
s1 & 1.6 & 11.6 & 11.9 & 27 & 1.21 \\
s2 & 1.3 & 9.41 & 10.7 & 50 & 1.24 \\
\bottomrule
\end{tabular}
\end{table}

\paragraph{Chips with heater crosstalk.} An earlier chip model adds to the same eight chips a fixed linear crosstalk of
5\% (10\% for strong errors) between neighbouring phase heaters (in the order MZI, ring~1, ring~2 within and across
units), acting on the commands and fitted in calibration. It
makes MZI commands non-periodic, so MZI phases are bounded to $[0,2\pi]$ there. All eight chips pass calibration, and Calibrated again matches Oracle; network starts again beat random starts several times over. The study below uses these chips
and the 64-head network.

\paragraph{Unmodelled physics.} Five effects are added to the true chip only: a nonlinear heater response, phase $u+bu^2/u_r$ for a command $u$ of full range $u_r$ ($2\pi$, or $\pi$ for
rings), with $b=0.07$ on every heater and coupler phase shifter; a wavelength-dependent coupling ($\pm10\%$ at
the band edges); a grating envelope 40\nm{} wide, centred at 1550\nm{} $\pm3$\nm{} (s.d.), with a 1\% power drift (pessimistic, since
a measurement is normally divided by that of a reference waveguide); dispersion, $\mathrm{d}n_g/\mathrm{d}\lambda=-10^{-3}$
per nm; and a laser offset ($\sigma=0.02$\nm{}). Calibrated as before, the plain model stops at 30--50 times the
noise, and LSQ on it fits tens to hundreds of times worse than the Oracle (Table~\ref{si:stab:calibration}). A
physics-extended model, with these effects as free parameters (105 parameters) and calibrated from the same 800 spectra,
recovers them on five chips: their parameters come back within a few percent, and LSQ on it fits within 1.2--1.6 times the
Oracle, keeping for each chip the better of two starts (from the plain fit or from scratch). Its residual still stays above
the noise. On the other three chips it stops at 0.23--0.25 RMS with offsets wrong by 0.7--1.4~rad, a wrong branch of the
offsets rather than a missing effect. Whenever one start reaches a much lower residual, it also scores better, so the
residual alone picks the calibration to keep. A model that misses part of the physics thus shows it in its residual, and a model that includes
the missing effects recovers most of the loss.

\paragraph{Heater gain and nonlinearity.} When every heater also has its own gain (5\% spread, 10\% for strong
errors) and quadratic response ($b_i=0.07\pm30\%$), fitting both in the calibration model brings LSQ within 1.5 times the
Oracle on the chips where that larger fit converges, three of eight (n0, n3 and s2); on the others it
stalls, which its residual shows.

\endgroup

\end{document}